\documentclass[conference]{IEEEtran}
\IEEEoverridecommandlockouts

\usepackage{amsmath}
\usepackage{empheq}
\usepackage{algorithmic}
\usepackage{graphicx}
\usepackage{mathtools}
\usepackage{xcolor}
\usepackage{comment}
\usepackage{amssymb}
\usepackage{ragged2e}
\usepackage[caption=false,font=footnotesize]{subfig}
\usepackage{cite}
\usepackage[justification=centering]{caption}
\def\BibTeX{{\rm B\kern-.05em{\sc i\kern-.025em b}\kern-.08em
    T\kern-.1667em\lower.7ex\hbox{E}\kern-.125emX}}

\usepackage[utf8]{inputenc}
\usepackage{hyphenat}
\usepackage{algorithm}
\usepackage{multirow}
\usepackage{multicol}

\usepackage{mwe}

\usepackage{tabularx,booktabs}
\usepackage{makecell}

\usepackage[a4paper,
        bindingoffset=0.24in,
        left=.6in,
        right=.6in,
        top=1.9cm,
        bottom=4.5cm,
        footskip=.25in]{geometry}
\begin{document}

\title{Energy Scheduling in Low Power Practical and Off-Grid DC Nanogrid for Energy Trading \thanks{F. Altay and R. Rojas-Cessa are with Network and Intelligent Systems Lab. at Dept. of Electrical and Computer Engineering, New Jersey Institute of Technology, NJ, 07102. Email: \{fa472, rojas\}@njit.edu. Y. Xu and Z. Dong are with Dept. of Electrical and Computer Engineering, New York Institute of Technology, New York, NY. Email: \{yxu66, ziqian.dong\}@nyit.edu. Citation of this paper: F. Altay, Y. Xu, Z. Dong, R. Rojas-Cessa, Energy Scheduling in Low Power Practical and Off-Grid DC Nanogrid for Energy Trading, in Proc. of IEEE URTC 2026, pp: 1-6, October 2026.}}

\author{Ferit Altay,~\IEEEmembership{Student Member,~IEEE}, Yihan Xu,~\IEEEmembership{Graduate Student Member,~IEEE}, \\Ziqian Dong,~\IEEEmembership{Senior Member,~IEEE},
and Roberto Rojas Cessa,~\IEEEmembership{Senior Member,~IEEE}}

\maketitle

\begin{abstract}
Rural households in sparsely populated off-grid communities often cannot afford individual solar and energy storage systems. For affordability, the households in such communities can jointly acquire photovoltaics and batteries and schedule the distribution of energy. However, it remains to find a schedule that offers an optimal level of satisfaction to the households, while considering differences in their energy consumption patterns. This paper presents a comparative study of energy scheduling for a peer-to-peer (P2P) Direct Current (DC) nanogrid in a sparsely populated off-grid community with limited energy and energy storage. As a base-case, we consider a nanogrid with a single prosumer and eight consumers.
To test a set of complementary schedules, we use a physical model to characterize the energy-loss chain from the photovoltaic panel to the consumer batteries. We then evaluate how different scheduling policies affect energy utilization and service performance.
Results show that delivery in large, infrequent waste production capacity. A schedule that delivers once every six days meets only about 4\% demand versus 20\% when the same total is delivered in smaller daily amounts instead, roughly five time more. Priority-threshold schemes stay competitive except when resupply waits too long (17\% vs. 20\%). Splitting production among the longest-waiting consumers reaches the highest utilization observed, matching the daily fairness-optimal ceiling.
This evaluation is conducted through simulation over one year on an hourly basis, using measured irradiance and temperature data from Marsabit, Kenya.
\end{abstract}


\section{Introduction}
\label{sec:introduction}

In many sparsely populated rural communities, particularly in sub-Saharan Africa, access to reliable electricity supply remains limited. In these regions, extending the traditional power grid is economically nonviable because households are geographically dispersed and electricity demand is relatively low. Standalone solar home systems offer an alternative. However, individual households are required to purchase and maintain solar panels and battery storage equipment, but for many households those costs may be unaffordable \cite{perriment2025}.

A shared Direct Current (DC) Nanogrid offers a trade-off approach between centralized grid extension and fully independent solar home systems. Rather than installing complete power generation and energy storage systems in every household, a nanogrid concentrates photovoltaic generation and storage capacity into one or a few households, who can then distribute the energy to neighboring households via a shared DC distribution bus.
The integration of power generation and energy storage resources enables a reduction of initial capital investment and improves the efficiency of electricity utilization among households \cite{rojas2018energy, xu2012allocation}. However, this approach faces challenges not found in standalone household systems, especially during energy transmission and battery charging. Furthermore, the residual remaining energy must also be distributed for efficient use.

Therefore, this paper investigates the challenges associated with the coupled physical characteristics and scheduling strategies of a peer-to-peer (P2P) DC nanogrid comprising one prosumer household, who generates the power and consumes it, and multiple consumer households, as a base model.

\begin{figure}[!t]
\centering
\includegraphics[width=\columnwidth]{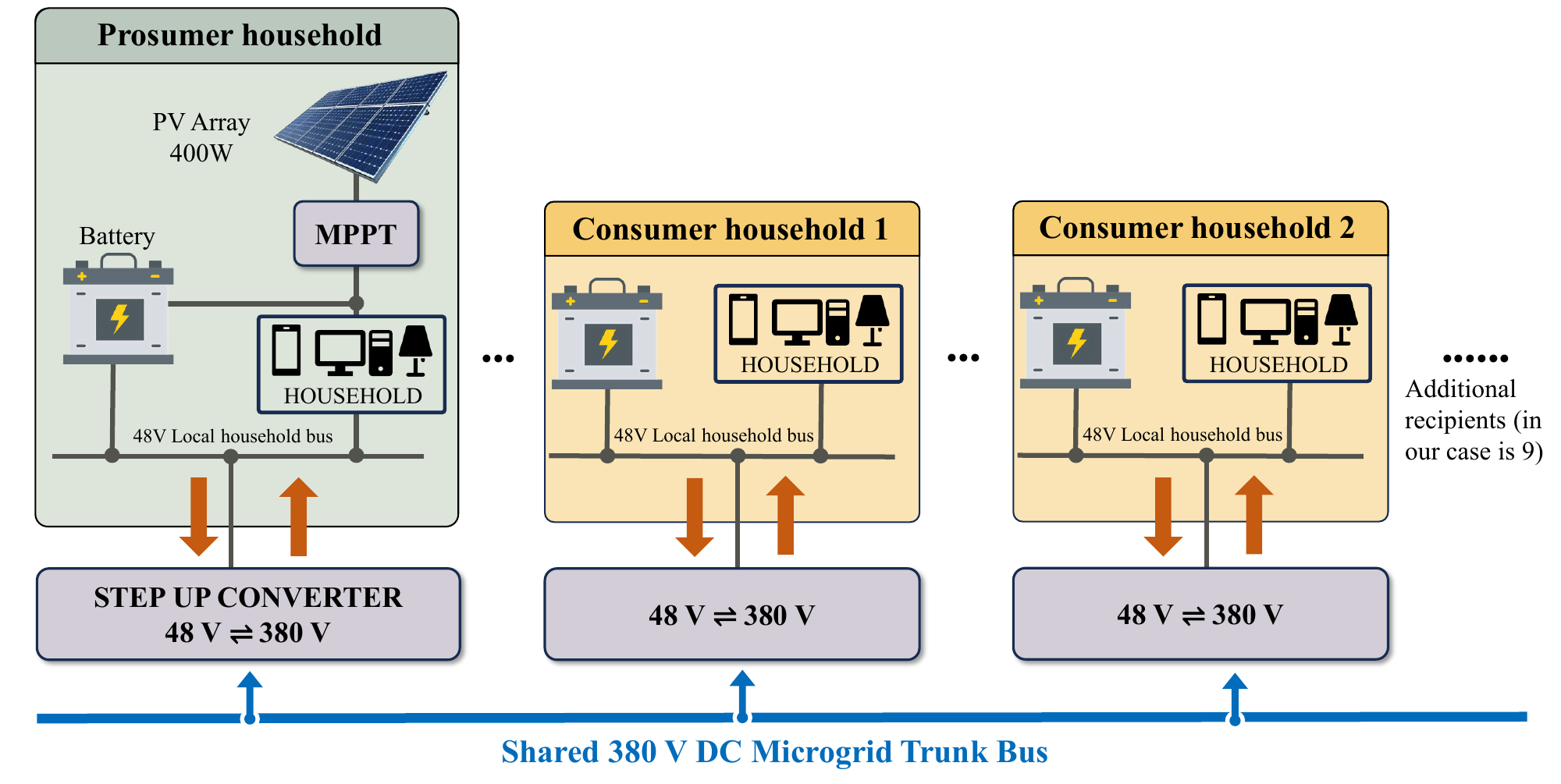}
\caption{System infrastructure: A solar-powered prosumer household feeds a 380~V DC trunk bus, which steps down (380~V$\leftrightarrow$48~V) to supply eight consumer households with local batteries, the prosumer forming the ninth.}
\label{fig:infrastructure}
\end{figure}

\section{Related Work}
\label{sec:related_work}

Previous research on the design of off-grid and sparsely populated nanogrids has focused primarily on physical system design or peer-to-peer (P2P) allocation mechanisms.
One research direction focuses on the physical architecture of rural DC Nanogrids and the advantages of resource sharing within them.
Nasir et al. \cite{ref_offgrid_sizing} proposed a distributed generation and storage architecture for rural DC microgrid, allowing excess generation and storage capacity to be shared among households. Richard et al. \cite{richard2022} developed a decentralized DC microgrid that interconnects solar-battery nanogrids serving four to six households each and validated the architecture from laboratory testing to field deployment in Madagascar. These studies demonstrate the feasibility of shared rural DC infrastructure.
However, their primary focus remains on architecture, control, and resource utilization. They do not address how a limited energy supply should be scheduled among individual consumer households.

Other existing work focuses on how energy is shared or allocated among interconnected households. Sayed et al. \cite{sayed2024} developed an IoT-enabled P2P solar-energy-sharing system for rural communities and evaluated a dynamic sharing algorithm using four interconnected solar home systems. Their results demonstrate the feasibility and resource-utilization benefits of households energy sharing, but the study evaluates a single sharing approach rather than comparing alternative scheduling policies. In addition, Zhang et al. \cite{ref_p2p_trading} modeled peer bidding as a non-cooperative game within a microgrid. Such market-based approaches allocate energy through prices and bids, while the present study considers how a single energy-limited prosumer directly distributes energy delivery among multiple consumers by using a scheduling scheme.

The framework proposed in this paper combines both directions by developing a physical loss model of the distribution infrastructure and by proposing a scheduling scheme to allocate the limited amount of available energy among consumers. 
Section~\ref{sec:loss_chain} presents the physical loss-chain model from the prosumer panel to the consumer battery.
Section~\ref{sec:scheduling_model} introduces the scheduling schemes evaluated in this work.
Section~\ref{sec:results} describes the evaluation of the performance of the considered schemes across a range of household demand levels, then introduces four dispatch strategies and compares all ten at a fixed demand level. Section \ref{sec:conclusion} presents our conclusions.

\section{Physical Loss Chain Model}
\label{sec:loss_chain}

Energy delivered from a prosumer's panel to a consumer's battery passes through five lossy stages: panel temperature derating, Maximum Power Point Tracking (MPPT) conversion, bidirectional DC-DC conversion (twice, once at each end of the trunk), and resistive cable loss. This section characterizes all five stages analytically; the scheduling evaluation in Section~\ref{sec:scheduling_model} onward uses production after panel derating and MPPT conversion as its supply input, with the remaining stages assessed separately below. Fig.~\ref{fig:infrastructure} shows an overview of the system infrastructure.
A prosumer household steps up its local 48~V bus to a shared 380~V DC bus through a bidirectional 48~V to 380~V converter. The shared bus serves eight consumer households and the prosumer itself, nine households in total. Each consumer household steps down the voltage via a dedicated 380~V to 48~V converter to charge a local battery.

\subsection{Solar Panel Output}

Cell temperature is derived from ambient temperature and irradiance using the Nominal Operating Cell Temperature (NOCT) \cite{iec61215}:
\begin{equation}
T_{cell} = T_{amb} + \frac{NOCT - 20}{800} G(i)
\label{eq:tcell}
\end{equation}
where $T_{amb}$ is the ambient temperature, $T_{cell}$ is the estimated operating temperature of the photovoltaic cells, $i$ denotes the hour of the year and $G(i)$ is the plane-of-array irradiance.
The panel DC output is then calculated by scaling its Standard Test Conditions (STC) rating according to the sun irradiance and correcting for cell temperature:
\begin{equation}
P_{panel} = P_{STC} \frac{G(i)}{1000} \big[1 + \gamma (T_{cell} - 25)\big]
\label{eq:ppanel}
\end{equation}
where $P_{panel}$ is the estimated power produced, $P_{STC}$ is the panel's rated maximum power under STC, and $\gamma$ is the temperature coefficient of the panel's maximum power.

In this study, the Jinko JKM400M-54HL4-V module is used as the reference panel. The parameter values are $P_{STC}=400$~W, $NOCT=45^{\circ}$C, $\gamma=-0.35\%/^{\circ}\mathrm{C}$. The resulting annual DC energy estimate is compared to a Photovoltaic Geographical Information System (PVGIS) estimate based on the empirical model \cite{huld2011} for the same location and panel class. The two annual DC energy estimates differ by 3.48\%.

\begin{figure}[!t]
\centering
\includegraphics[width=\columnwidth]{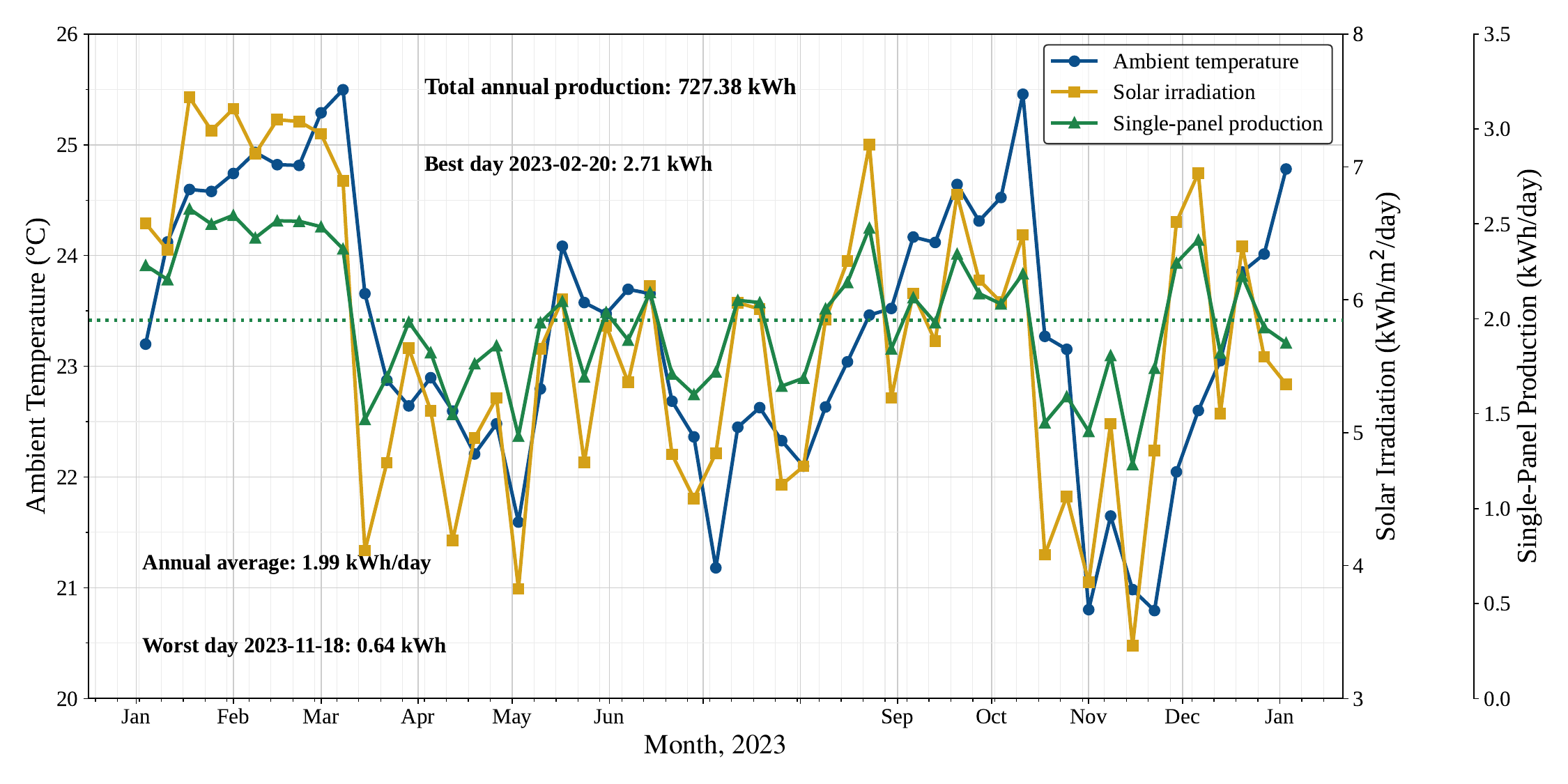}
\caption{2023 Marsabit, Kenya weather record: ambient temperature, solar irradiation, and single-panel daily production, computed from Eq.~\eqref{eq:tcell} and Eq.~\eqref{eq:ppanel}. Total annual production, 727.38~kWh, and annual average, 1.99~kWh/day.}
\label{fig:yearly_production}
\end{figure}

\subsection{Energy Conversion and Transmission Losses}

The energy produced by the solar panel first passes through the Maximum Power Point Tracking (MPPT) conversion:
\begin{equation}
E_1 = \eta_{MPPT} ~E_0  
\label{eq:mppt}
\end{equation}
where $E_0$ is the DC energy produced by the solar panel and supplied to the MPPT, $E_1$ is the DC energy available at the output of the MPPT, and $\eta_{MPPT}$ is the MPPT conversion efficiency. The Victron SmartSolar MPPT 100/20 controller, rated for 1160~W of photovoltaic input at 48~V and therefore suitable for the 400~W reference panel, specifies a maximum efficiency of 98\% \cite{mppt_ref}. As this is a peak value at a single operating point, $\eta_{MPPT}=0.95$ is adopted to represent operation across the full range of daily irradiance and partial-load conditions.

Following the MPPT conversion, the energy is transferred between the 48-V household-side system and the 380-V DC trunk. Bidirectional DC-DC conversion is applied once at the prosumer end and once at the consumer end:
\begin{equation}
E_{out} = \eta_{conv} ~E_{in} 
\label{eq:conv}
\end{equation}
where $E_{in}$ is the energy entering one bidirectional DC-DC conversion stage, $E_{out}$ is the energy available at the output of that stage, and $\eta_{conv}$ is the conversion efficiency, based on the typical rating of the TDK-Lambda EZA2500-32048 bidirectional DC-DC converter \cite{tdklambda}.

After conversion at the prosumer end, energy is transmitted to the consumers through the shared DC trunk. The average trunk current over a transfer window of duration $t$ is calculated as:
\begin{equation}
I = \frac{E}{t~V}
\label{eq:current}
\end{equation}
where $V$ is the nominal DC trunk voltage.

Because the copper resistivity increases with temperature, the reference resistivity at $20^{\circ}\mathrm{C}$ is corrected for the assumed cable-operating temperature \cite{iec60228}:
\begin{equation}
\rho_T = \rho_{20}\big[1 + \alpha(T-20)\big]
\label{eq:resistivity}
\end{equation}
where $\alpha$ is the temperature coefficient of copper resistivity and $T$ is the cable operating temperature, approximated here by the worst-case ambient temperature.
Using the temperature-calibrated resistivity, the round-trip cable resistance and resistive power loss are calculated as follows \cite{iec6036452}:
\begin{equation}
R = \frac{2\rho_T L}{A}, \qquad
P_{loss} = I^2 R, \qquad
E_{loss} = P_{loss}\, t
\label{eq:cableloss}
\end{equation}
where $R$ is the round-trip cable resistance, $L$ is the one-way cable length, $A$ is the conductor cross-sectional area, $P_{loss}$ is the resistive power loss, and $E_{loss}$ is the energy lost over a transfer window of duration $t$.

In the low-current export scenario ($I\approx0.06$~A), the resulting cable efficiency is greater than 99.9\%. When the charge power is equivalent to 20\% of the battery's capacity, for which the trading current is $I\approx7.89$~A, the cable efficiency decreases to approximately 95\%.

\subsection{Sequential and Simultaneous Multi-Consumer Delivery}

The order of delivery affects the total cable loss even though converter losses remain constant.
The $N$ consumers are assumed to be equally geographically spaced along the shared DC trunk with adjacent spacing $d$, each drawing trunk current $i$ for a delivery session of duration $t$.
Under sequential delivery, the prosumer serves one consumer at a time, so the trunk carries only that consumer's energy supply:
\begin{equation}
L_{seq} = i^2 \sum_{k=1}^{N} R(k d) \, t,
\label{eq:lseq}
\end{equation}
where consumer $k$ is located at a one-way distance $kd$ from the prosumer and $R(kd)$ is the round-trip cable resistance  (Eq.~\eqref{eq:cableloss}).
For simultaneous delivery, all $N$ consumers are served at once, so the segment closest to the prosumer carries the combined current of every downstream consumer:
\begin{equation}
L_{sim}
=
\sum_{j=1}^{N}
\big[(N-j+1)\,i\big]^2 R_{seg} \, t
\label{eq:lsim}
\end{equation}
where $R_{seg}$ is the round-trip resistance of a single segment, obtained from Eq.~\eqref{eq:cableloss} with $L=d$.
Because resistive loss scales with $I^2$, the two expressions differ only by $\sum k^2$ against $\sum k$, giving 	$L_{sim}/L_{seq} = 204/36 \approx 5.7$ for $N=8$
At $i=0.1373$~A, this corresponds to $L_{seq}\approx0.0466$~Wh against $L_{sim}\approx0.2638$~Wh
Sequential delivery therefore trades a total rotation time of $Nt$ for roughly six times lower cable loss, whereas simultaneous delivery completes within a single session of duration $t$.

\subsection{Battery Model and Overall Efficiency}
The battery model accounts for charge and discharge losses using the Round-Trip Efficiency (RTE). Assuming charge and discharge efficiencies are the same, the RTE is divided symmetrically between the two directions:
\begin{equation}
\eta_{charge} = \eta_{discharge} = \sqrt{RTE}, 
\label{eq:rte}
\end{equation}
where $\eta_{charge}$ is the fraction of the energy entering the battery that is stored during charging,
$\eta_{discharge}$ is the fraction of the stored energy delivered by the battery during discharging.
A DC round-trip RTE equal to 94\% at $25^{\circ}\mathrm{C}$ is used as a representative value for pack-level LiFePO$_4$ stationary battery storage \cite{rte_ref}. The battery is operated between $SoC_{min}=0.20$ and $SoC_{max}=0.80$, corresponding to the selected daily-cycling window for LiFePO$_4$ battery \cite{socwindow}.

Chaining the three fixed-percentage stages together gives the overall efficiency ceiling before cable loss, where:
$\eta_{MPPT}
\,\eta_{conv}^2
=
0.95 \times 0.92 \times 0.92
=
0.8041. $
Cable loss is current-dependent (Eq.~\eqref{eq:cableloss}) rather than fixed, so the end-to-end efficiency sits at or below this 80.41\% ceiling depending on the trunk current. This ceiling characterizes the conversion, transmission, and storage stages analytically; the scheduling evaluation in Section~\ref{sec:scheduling_model} onward is computed directly from post-MPPT panel production, without applying the DC-DC conversion, cable-loss, or battery RTE factors derived above.

\section{Evaluation of Scheduling Schemes}
\label{sec:scheduling_model}

We evaluate six scheduling schemes in the considered scenario; a nanogrid for nine households in total. The schemes include fixed-cadence supply, priority-threshold dispatch, and a deadline-based scheme. Each scheme is simulated for 365 days at an hourly basis under post-MPPT panel production computed from measured 2023 Marsabit, Kenya weather data (Fig.~\ref{fig:yearly_production}), following Eqs.~\eqref{eq:tcell}--\eqref{eq:mppt}. The evaluation is repeated with different household energy demands, and performance is measured using the annual supply ratio, aggregated across all nine households, calculated from the total energy demand and the total energy delivered.

\subsection{Scheduling Schemes}
The following six scheduling schemes are evaluated in the simulation. The first three use fixed periodic delivery schedules, whereas Deep-Discharge Priority and Shallow-Discharge Priority use consumption-based eligibility thresholds, and Least Laxity First (LLF) ranks consumers by real-time urgency. The resupply frequency under the two priority schemes depends on each consumer's consumption history rather than on a fixed calendar.\\
\noindent \textbf{221.4 Wh Daily.} A fixed amount delivered to each consumer every day, equal to the real annual production divided across 365 days and the nine households.\\
\noindent \textbf{664.3 Wh every 3 Days.} The same underlying daily figure as 221.4 Wh Daily, delivered as a real lump every 3 days rather than split across each day.\\
\noindent \textbf{1,328.5 Wh every 6 Days.} The same underlying daily figure as 221.4 Wh Daily, delivered as a real lump every 6 days.\\
\noindent \textbf{Deep-Discharge Priority.} A consumer becomes eligible for resupply once its cumulative energy consumption since the previous resupply reaches 0.8$x$, where $x$ is its baseline daily demand. Each eligible consumer is then resupplied to 80\% of the gap between its current charge and full allotment. This scheme also includes an additional 50~Wh/day water-pump load that is activated randomly at one hour each day.\\
\noindent \textbf{Shallow-Discharge Priority.} The same rule as Deep-Discharge Priority, but eligibility triggers at 0.2$x$, and each eligible consumer is refilled to 25\% of its own gap to full.\\
\noindent \textbf{Least Laxity First (LLF).} Each day, every consumer is ranked by hours-to-empty, current charge divided by hourly consumption rate, most urgent first. No eligibility threshold applies: consumers are refilled to 30\% of their own gap to full, in that ranked order, until production is exhausted. Ties are broken by a daily-rotating priority.

Consumer battery capacity is treated as non-binding in this evaluation. Each consumer's specified daily energy demand is distributed uniformly over the 12-hour active period from 6:00 am to 6:00 pm. During each active hour, the consumer requests one-twelfth of its daily demand from its local battery.
If the available battery energy is insufficient, only the remaining battery energy is supplied, and the unsatisfied portion is recorded as unmet demand.
After each hour, the supplied energy is subtracted from the consumer's battery balance and added to its cumulative consumption since the most recent resupply. This cumulative consumption determines resupply eligibility under the priority-threshold policies and is reset whenever a resupply occurs.

For the three periodic schedules, all consumers are scheduled to receive the same amount on each delivery day. If the total scheduled delivery exceeds the available daily production, the available energy is divided equally among the nine households.
Each consumer therefore receives the scheduled amount when sufficient energy is available and an equal share of the available production otherwise. No delivery occurs on non-scheduled days.
Scheduling performance is evaluated using the annual supply ratio:
\begin{equation}
\text{Supply Ratio}
=
\frac{\text{Annual energy served}}
{\text{Annual energy demanded}}
\times 100\%
\label{eq:supplyratio}
\end{equation}

\section{Evaluation Results}
\label{sec:results}

\subsection{Scheduling Schemes: Supply Ratio}

\begin{figure}[!t]
\centering
\includegraphics[width=\columnwidth]{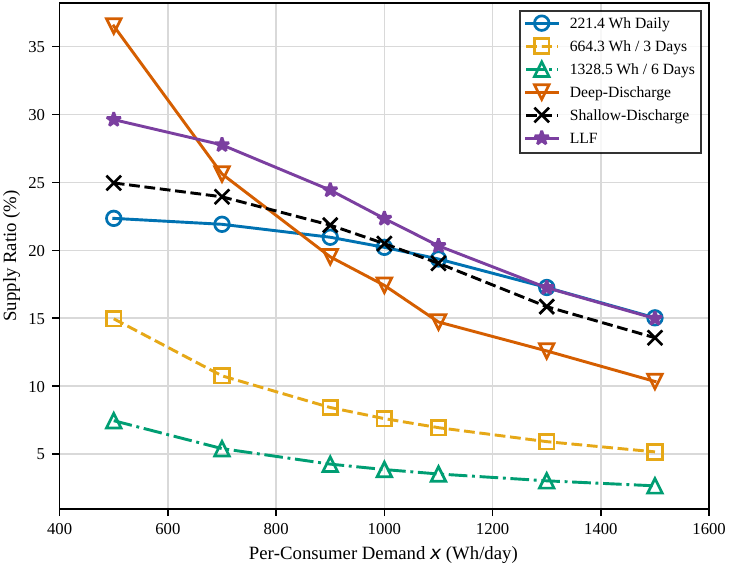}
\caption{Supply ratio vs. per-consumer demand $x$, all six schemes defined in Section~\ref{sec:scheduling_model}, Marsabit weather.}
\label{fig:supply_ratio_vs_demand}
\end{figure}

Fig.~\ref{fig:supply_ratio_vs_demand} shows the supply ratio of the six schemes across a range of per-consumer demand under the Marsabit weather. All six schemes degrade smoothly as $x$ increases. Deep-Discharge Priority starts highest among the schemes at low demand, 36.51\% at $x=500$~Wh/day, but declines the fastest, falling below both 221.4 Wh Daily and Shallow-Discharge Priority by $x=900$~Wh/day. LLF remains the strongest performer across most of the range, and 1,328.5 Wh every six days remains the weakest one. Deep-Discharge Priority's supply ratio is computed against a larger annual demand than the other five schemes, because its water-pump load adds 18,250~Wh per consumer per year; that addition is a fixed quantity, so its share of total demand falls from 9.1\% at $x$=500~Wh/day to 3.2\% at $x$=1,500~Wh/day.

Table~\ref{tab:supply_ratio_x1000} compares the annual demand, annual delivery, and the supply ratio of the six schemes defined above, under Marsabit weather at $x$=1,000~Wh/day. LLF achieves the best overall performance, 22.34\%, followed closely by Shallow-Discharge Priority at 20.49\%. Deep-Discharge Priority's demand figure, 383,250 Wh/house rather than the 365,000 Wh/house shown for every other scheme, reflects its additional water-pump load. 1,328.5 Wh every 6 Days shows the weakest performance, 3.87\%, its large, infrequent lump deliveries rarely matching what real daily production can support.
\begin{table}[t]
\caption{Yearly energy demand, delivered energy, and supply ratio under Marsabit weather at $x=1{,}000$~Wh/day.}
\label{tab:supply_ratio_x1000}
\centering
\footnotesize

\setlength{\tabcolsep}{3pt}
\renewcommand{\arraystretch}{1.12}

\begin{tabularx}{\columnwidth}{
    >{\raggedright\arraybackslash}X
    >{\centering\arraybackslash}p{0.18\columnwidth}
    >{\centering\arraybackslash}p{0.18\columnwidth}
    >{\centering\arraybackslash}p{0.18\columnwidth}
}
\toprule
\textbf{Schedule}
&
\textbf{Yearly Demand (Wh/house)}
&
\textbf{Yearly Delivered (Wh/house)}
&
\textbf{Supply Ratio (\%)} \\
\midrule

\textbf{221.4 Wh Daily}
& 365,000.0
& 73,814.2
& 20.22 \\
\hline
\textbf{664.3 Wh / 3 Days}
& 365,000.0
& 27,809.0
& 7.62 \\
\hline
\textbf{1,328.5 Wh / 6 Days}
& 365,000.0
& 14,124.2
& 3.87 \\
\hline
\textbf{Deep-Discharge (80\% Refill)}
& 383,250.0
& 66,777.8
& 17.42 \\
\hline
\textbf{Shallow-Discharge (25\% Refill)}
& 365,000.0
& 74,805.6
& 20.49 \\
\hline
\textbf{LLF (30\% Refill, RR)}
& 365,000.0
& 81,542.7
& 22.34 \\

\bottomrule
\end{tabularx}
\end{table}

\subsection{Dispatching Strategies: Demand Met and Wait-Time}

To examine how dispatch order, allocation granularity, and eligibility
rules affect service performance, four new dispatch strategies, Round-Robin, First-Come First-Served (FCFS), 1/2 Split, and 1/9 Split, are introduced and compared alongside the six schemes defined in Section~\ref{sec:scheduling_model}, giving ten scheduling and dispatch strategies in total.
The four new strategies use a common eligibility rule: a consumer
becomes eligible for resupply when its battery is empty and remains
eligible until served. Because real production is the binding constraint at this demand level, supply ratio alone separates these four only by how completely each one uses a day's production, and cannot distinguish strategies that use it equally well. Wait-time, defined as a secondary metric for an interval from when a consumer becomes eligible until resupply begins, explains how each strategy distributes the same limited production over time. 

\textbf{Round-Robin:} A rotating pointer advances by one position each day. Eligible consumers are served, 1,000~Wh (one full day's demand) each, in rotation order starting from the current pointer position, until that day's real production is exhausted.

\textbf{FCFS:} Eligible consumers are served in order of eligibility time, earliest first, equivalently longest-waiting first, 1,000~Wh each, until production is exhausted. Ties (two consumers becoming eligible in the same hour) are broken by a daily-rotating priority, so no single consumer permanently benefits from tie outcomes.

\textbf{1/x Split:}
Under the 1/2 Split strategy, that day's real production is divided into two
equal allocations.
Under the 1/9 Split strategy, that day's real production is divided into nine equal allocations, allowing up to nine eligible households to receive energy during the same daily dispatch. In both cases, allocations are assigned to the longest-waiting eligible consumers, up to the number of available shares, with ties resolved using the same daily rotating priority employed by FCFS.

\textbf{Deep-Discharge Priority, Shallow-Discharge Priority, and LLF:} All three retain the ranking rules, refill fractions, and tie-break behavior defined in Section~\ref{sec:scheduling_model}.

\begin{figure}[!t]
\centering
\includegraphics[width=\columnwidth]{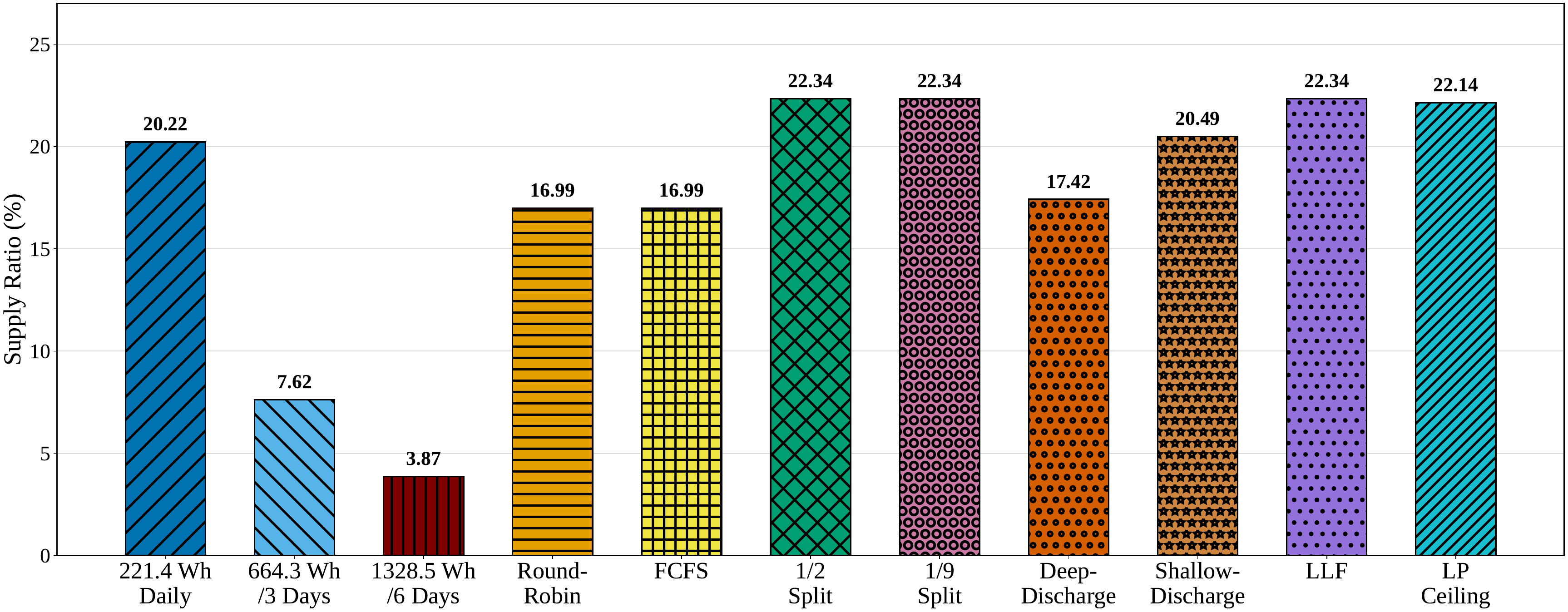}
\caption{Annual supply ratio, all ten scheduling and dispatch strategies plus the LP Ceiling, Marsabit weather, $x=1{,}000$~Wh/day.}
\label{fig:demand_met_six}
\end{figure}

\begin{figure}[!t]
\centering
\includegraphics[width=\columnwidth]{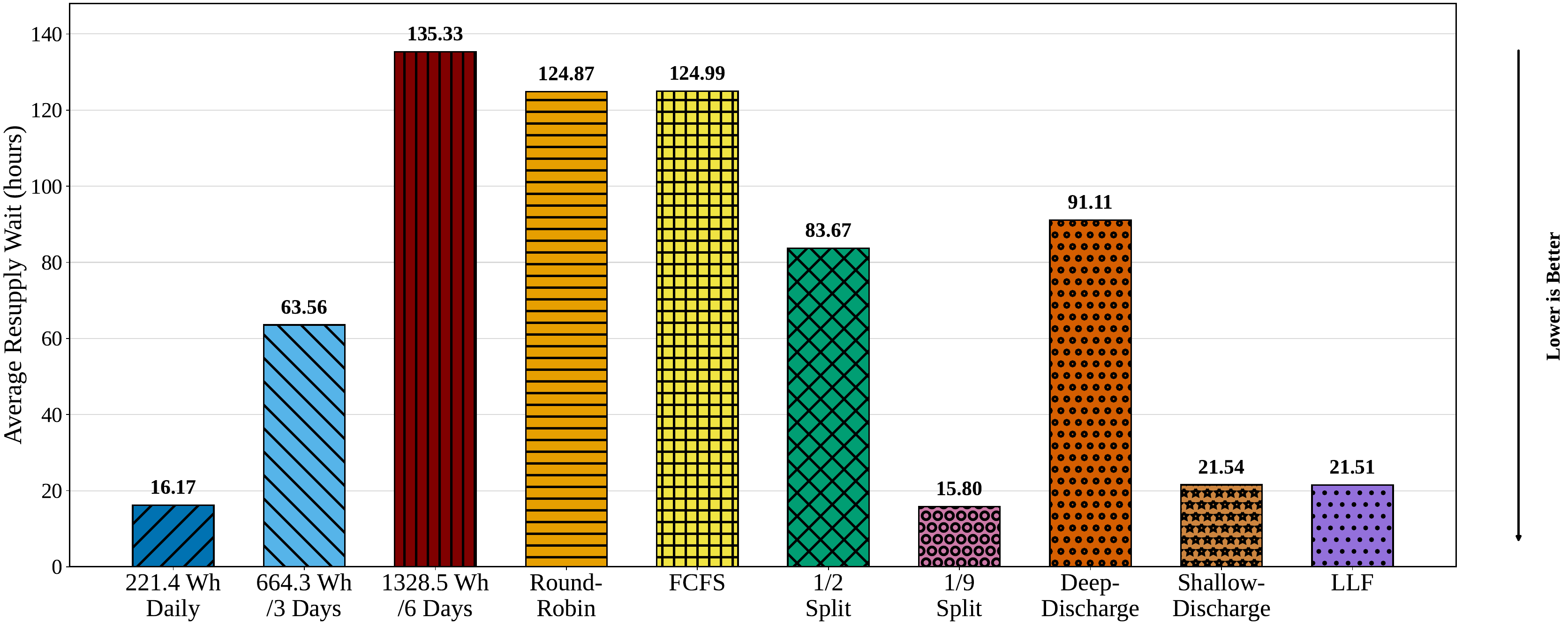}
\caption{Average resupply wait, all ten scheduling and dispatch strategies, Marsabit weather, $x=1{,}000$~Wh/day.}
\label{fig:wait_time_six}
\end{figure}

Alongside these ten strategies, Fig.~\ref{fig:demand_met_six} also reports an LP Ceiling, a linear program solved independently for each real day, allocating that day's actual production among the nine households to maximize the fraction of demand received by the worst-off households, subject to no consumer receiving more than production allows or more than its own daily need. This is not a deployable dispatch strategy; it represents the provably best possible daily fairness outcome achievable given that day's real production alone, and serves as a theoretical benchmark against which the ten strategies above can be measured. Because it allocates a share to every consumer every day rather than queuing consumers for discrete resupply events, there are no resupply events to time, so no comparable wait-time metric exists for it and it is omitted from Fig.~\ref{fig:wait_time_six}.

Figs.~\ref{fig:demand_met_six} and \ref{fig:wait_time_six} compare the supply ratio and average resupply wait of all ten scheduling and dispatch strategies together. 1/2 Split, 1/9 Split, and LLF share the highest supply ratio, 22.34\%, closely followed by Shallow-Discharge Priority at 20.49\% and 221.4 Wh Daily at 20.22\%.
Because real production is the binding constraint at this demand level, strategies that fully allocate the available production converge to the same aggregate supply ratio regardless of dispatch order. Round-Robin and FCFS fall short of that figure, at 16.99\%, because they serve in fixed 1,000~Wh blocks: whatever remains of a day's production after the last whole block goes undelivered, averaging 483~Wh, or 24.2\% of mean daily production.

Placed alongside the other nine strategies, 221.4 Wh Daily's average wait, 16.17~h, is the second-shortest of all ten, trailing only 1/9 Split's 15.80~h, followed by LLF at 21.51~h and Shallow-Discharge Priority at 21.54~h. Among the three strategies tied for the highest supply ratio, 1/2 Split waits 83.67~h, so 1/9 Split is the only one that is simultaneously tied for the highest supply ratio and has the single shortest average wait; every other strategy trades one dimension for the other. 664.3 Wh every 3 Days waits 63.56~h, Round-Robin and FCFS require over 124~h, and 1,328.5 Wh every 6 Days is the slowest of all ten at 135.33~h, because these schedules rely on infrequent, large deliveries rather than frequent, small ones. Deep-Discharge Priority's wait, 91.11~h, reflects the cost of its high refill fraction: refilling one consumer to 80\% of its gap consumes much of a day's production, leaving the remaining consumers waiting longer.

\section{Conclusions}
\label{sec:conclusion}

We presented a complete physical loss-chain model for panel-to-consumer energy delivery in an off-grid DC Nanogrid, and, using post-MPPT panel production as the scheduling simulation's supply input, a simulation-based evaluation over one year using measured irradiance and temperature data from Marsabit, Kenya. Six scheduling schemes and four dispathing strategies were evaluated with a range of household demand levels.
1/2 Split, 1/9 Split, and LLF share the highest supply ratio among all strategies tested, but 1/9 Split is the only one that simultaneously achieves the shortest average resupply wait, making it the single best-rounded strategy once both energy delivery and timing are considered together. 

\bibliographystyle{IEEEtran}
\bibliography{references}

\end{document}